\documentclass[aps,prd,reprint,superscriptaddress,
amsmath,amssymb]{revtex4-2}

\usepackage[colorlinks=true,allcolors=blue]{hyperref}
\usepackage{orcidlink}
\usepackage{tikz}
\hypersetup{pdfauthor={Adolfo Cisterna},pdftitle={Rotating black holes in a five-dimensional magnetic Bertotti--Robinson background}}

\begin{document}

\title{Rotating black holes in a five-dimensional magnetic Bertotti--Robinson background}

\author{Adolfo Cisterna\,\orcidlink{0000-0002-6949-7882}}
\email{adolfo.cisterna.r@mail.pucv.cl}
\affiliation{Sede Esmeralda, Universidad de Tarapac\'a, Avenida Luis Emilio Recabarren 2477, Iquique, Chile}

\begin{abstract}
We construct two exact families of rotating black holes
immersed in a magnetic Bertotti--Robinson universe in
five dimensions. The construction relies on a singular
Ricci-flat seed whose warped structure allows a magnetic
Harrison transformation to generate the homogeneous
$\mathrm{AdS}_3\times S^2$ background. Starting from
the vacuum black-hole seed underlying the static
solution, we introduce rotation by means of the
inverse-scattering method prior to magnetisation.
Within the class of dressing transformations considered
here, the simultaneous introduction of two independent
rotation parameters leads to a loss of Lorentzian
signature outside the horizon. Nevertheless, the
existence of two independent planes of rotation allows
for two inequivalent constructions based on singly rotating seeds.
Magnetisation along a hypersurface-orthogonal axial
Killing field yields a solution of five-dimensional
Einstein--Maxwell theory, whereas magnetisation along
a twisted axial Killing field naturally leads to a
solution of ungauged minimal supergravity, with a
nonvanishing Chern--Simons contribution to the Maxwell
equations. In the latter case, electromagnetic
interactions induce a horizon Page charge and a second
horizon angular momentum, despite the vanishing of the
corresponding horizon angular velocity. Both families
possess regular, nondegenerate horizons of spherical
topology and are asymptotically locally
$\mathrm{AdS}_3\times S^2$. They reduce to the same
static black hole in the absence of rotation and
recover the singly rotating Myers--Perry geometry
in the limit of vanishing magnetic field.
A particularly striking feature of both constructions
is that the introduction of rotation preserves the
regularity of the domain of outer communication,
thereby avoiding the naked ring singularity encountered
in the analytic extension of the four-dimensional
Kerr--Bertotti--Robinson spacetime.
\end{abstract}

\maketitle
\raggedbottom

\section{Introduction}
\label{sec:introduction}

The construction of black holes immersed in homogeneous
electromagnetic fields has recently attracted renewed
attention following the discovery of the
Kerr--Bertotti--Robinson (Kerr--BR) family of
solutions~\cite{KerrBR2025}. Despite their appealing
local properties, the global structure of these
spacetimes reveals a rather striking feature.
The Schwarzschild black hole immersed in the
Bertotti--Robinson (BR) universe originally obtained
by Alekseev and Garc\'ia~\cite{AlekseevGarcia1996}
possesses a naked curvature singularity at the
antipodal pole of the magnetic two-sphere
\cite{OrtaggioAstorino2018}. The same singularity
is encountered in the appropriately extended static
limit of the Kerr--BR family
\cite{Ovcharenko:2026ooh,ZhouEtAl2026}, while its
rotating counterpart exhibits a naked ring
singularity accessible from the exterior region
\cite{Zhou:2026tkm,Zhou:2026fvj,ZhouEtAl2026}.

In a recent work~\cite{Cisterna:2026rdb}, we have
shown that the introduction of an additional
spacetime dimension provides a natural geometrical
resolution of the antipodal singularity in the
static case. By applying a magnetic Harrison
transformation to a suitably constructed singular
Ricci-flat seed, we obtained an exact static black
hole immersed in a five-dimensional magnetic BR
universe, with asymptotically locally
$\mathrm{AdS}_3\times S^2$ geometry. The additional
rotational Killing direction allows the magnetic
two-sphere to close smoothly at the pole opposite
the black hole, yielding a completely regular
domain of outer communication. The solution
continuously recovers the Schwarzschild--Tangherlini
geometry in the limit of vanishing external
magnetic field.

Here we address the problem of incorporating rotation
into this construction. In five dimensions, the
existence of two independent planes of rotation,
together with the preferred axial direction selected
by the external magnetic field, gives rise to
inequivalent possibilities for generating rotating
black holes. Starting from the vacuum black-hole seed
of Ref.~\cite{Cisterna:2026rdb}, we employ the
inverse-scattering method to introduce rotation in
both planes. Within this construction, we encounter
an obstruction to the simultaneous activation of
both independent rotation parameters, which
manifests itself through a loss of Lorentzian
signature in the exterior region. This naturally
leads us to consider separately two families of
stationary vacuum seeds, each admitting a single
twisted axial Killing vector.

In the first family, rotation is introduced along
the $\psi$ direction, leaving the magnetising
Killing vector $\partial_\phi$
hypersurface-orthogonal. The magnetic Harrison
transformation employed in the static case
therefore remains applicable~\cite{Ortaggio:2004},
yielding a rotating black hole in five-dimensional
Einstein--Maxwell theory. In the second family,
rotation is introduced along the magnetic circle
itself, so that the Killing vector generating the
magnetisation possesses a nonvanishing twist.
The corresponding solution-generating
transformation naturally places the construction
within five-dimensional ungauged minimal
supergravity, where the Chern--Simons interaction
becomes dynamically relevant.

A particularly interesting feature of the latter
family is that magnetisation induces a second
angular momentum through electromagnetic
interactions. Consequently, although the vacuum
seed possesses a single independent rotation
parameter, the resulting black hole carries two
nonvanishing horizon angular momenta. Remarkably,
the induced angular momentum is present even
though the corresponding component of the horizon
angular velocity vanishes. The two families thus
provide physically distinct rotating
generalisations of the same static black hole
in a magnetic BR background.

Crucially, rotation preserves the regular exterior
of the static solution. Neither family develops the
naked ring singularity of the four-dimensional
Kerr--BR extension, as we show in
Sec.~\ref{subsec:curvature}.

The remainder of this paper is organised as follows.
In Sec.~\ref{sec:rotating-seeds}, we construct the
stationary vacuum seeds by means of the inverse-scattering
method and discuss the obstruction to introducing two
independent rotation parameters within this framework.
In Sec.~\ref{sec:einstein-maxwell}, we obtain the first
family of rotating black holes by magnetising along
a hypersurface-orthogonal Killing vector in
Einstein--Maxwell theory. Section~\ref{sec:supergravity}
is devoted to the second family, obtained by magnetising
along a twisted Killing vector in five-dimensional
ungauged minimal supergravity. In both cases, we
investigate the regularity of the symmetry axes, the
horizon geometry and the asymptotic behaviour of the
resulting spacetimes. In Sec.~\ref{sec:comparison},
we compare the physical properties of the two families,
with particular emphasis on their angular velocities,
angular momenta, electromagnetic charges and limiting
cases. Finally, in Sec.~\ref{sec:conclusions}, we
summarise our results and discuss possible extensions
of the present construction.
Appendix~\ref{app:explicit-solutions} gives the line elements and
Maxwell fields of both families explicitly in Boyer--Lindquist coordinates.

\section{Rotating vacuum seeds}
\label{sec:rotating-seeds}

The two axial Killing vectors of the static solution
play different geometrical roles. In the absence of the
black hole, $\partial_\psi$ generates rotations of the
spatial sections of $\mathrm{AdS}_3$, whereas
$\partial_\phi$ generates rotations of the magnetic
two-sphere. To investigate rotation in either plane,
we return to the singular vacuum black hole of
Ref.~\cite{Cisterna:2026rdb}, prior to magnetisation.

In canonical Weyl coordinates we write
\begin{equation}
 ds_{\rm vac}^2=G_{AB}dx^A dx^B+N(d\rho^2+dz^2),
 \qquad \det G=-\rho^2 ,
 \label{eq:rot-weyl}
\end{equation}
where $x^A=(t,\psi,\phi)$. The rod endpoints are
$z_1=-d$, $z_2=0$ and $z_3=\ell$, with $d,\ell>0$.
Defining
\begin{align}
 \mu_i&=\sqrt{\rho^2+(z-z_i)^2}-(z-z_i),\notag\\
 \bar\mu_i&=-\rho^2/\mu_i,\qquad H_{ij}=\rho^2+\mu_i\mu_j ,
\end{align}
we set $(u,v,w)=(\mu_1,\mu_2,\mu_3)$, $R=\rho^2$
and $D=d+\ell$. The static seed is given by
\begin{align}
 G_0&=\mathrm{diag}\left(-\frac{Rv}{2duw},
 \frac{R}{v},\frac{2duw}{R}\right),\notag\\
 N_0&=\frac{2dRuwH_{12}H_{23}}
 {H_{11}H_{22}H_{33}H_{13}^2}.
 \label{eq:rot-static}
\end{align}
The horizon occupies $0<z<\ell$, between the $\psi$-axis
on $-d<z<0$ and the $\phi$-axis on $z>\ell$. The interval
$z<-d$ is a curvature singularity of the vacuum seed.

\begingroup
\subsection{Introducing rotation into the vacuum seed}
\label{subsec:obstruction}

In the static construction of Ref.~\cite{Cisterna:2026rdb},
regularity fixes the direction of magnetisation. At the
appropriate field strength, magnetising along $\partial_\phi$
turns the singular half-line $z<-d$ into a regular axis
of the magnetic two-sphere. Magnetising along $\partial_\psi$
leaves the seed singular there. To recover this regular
black hole in the static limit, we therefore magnetise
both rotating seeds along $\partial_\phi$. When the seed
rotates along $\psi$, $\partial_\phi$ remains
hypersurface-orthogonal and magnetisation yields the
Einstein--Maxwell family. When the seed rotates along
$\phi$, $\partial_\phi$ acquires a twist and magnetisation
yields the family in ungauged minimal supergravity.

In the static seed, $G$ is diagonal and $\partial_t$
generates the horizon. To set the black hole in
rotation we keep the horizon rod at $0<z<\ell$ and
deform $G$ so that its null generator acquires an
angular component. In Weyl coordinates this introduces
a $t\psi$ or $t\phi$ component of the metric. The
deformation also changes $N$, whose sign determines
whether the $(\rho,z)$ plane remains spacelike.

We use the inverse-scattering method of Belinski and
Zakharov~\cite{BZ1978,BZ1979}. For details of the
removal and reinsertion procedure in five dimensions
we refer to Ref.~\cite{Pomeransky2006}. For the present
seed we associate one pole with each rod endpoint.
Each pole carries a polarisation vector specifying
which Killing directions it couples. We first remove
two solitons at $\mu_1$ and $\mu_2$ and an antisoliton
at $\bar\mu_3$, with vectors along $t$, $\psi$ and
$\phi$, respectively. This gives the auxiliary block
\normalcolor
\begin{equation}
 \widetilde G=\mathrm{diag}\left(
 \frac{uv}{2dw},-v,-\frac{2du}{w}\right).
\end{equation}
Reinserting the poles with the same vectors would return
the static seed. To introduce rotation we reinsert them
with the following Belinski--Zakharov vectors, written
in the order $(t,\psi,\phi)$,
\normalcolor
\begin{align}
 m_0^{(1)}&=(1,0,\gamma),\qquad
 m_0^{(2)}=(b_0,1,0),\notag\\
 m_0^{(3)}&=(a_0,e,1).
 \label{eq:rot-polarisations}
\end{align}
For example, $b_0$ gives the second vector a time
component, coupling $t$ to $\psi$. Similarly, $a_0$
couples $t$ to $\phi$ in the third vector. Both
parameters have dimensions of inverse length. We set
$\gamma=2da_0$ to cancel the leading coupling of the
first and third poles at infinity. On the branch with
$b_0=e=0$, this choice also ensures that the $\phi$-axis
closes at fixed time. The remaining parameter $e$ mixes
the two angular directions in the third vector.

We can now test whether both rotations are compatible
with a spacelike orbit space. The conformal factor
follows from the Gram determinant,
\[
 \frac{N}{N_0}=\frac{\det\Gamma}{\det\Gamma_0},
 \qquad
 \Gamma_{ij}=\frac{m^{(i)}\widetilde G\,m^{(j)T}}
                    {\rho^2+p_i p_j},
\]
where $(p_1,p_2,p_3)=(u,v,\bar\mu_3)$ and $m^{(i)}$
are the dressed row vectors. For the diagonal
$\widetilde G$ its generating matrix is obtained by
shifting $u,v,w$ by $-\lambda$, with $\lambda$ the
spectral parameter. We use the residues at the first
two poles and the value at the third, normalising the
respective $t$, $\psi$ and $\phi$ components to unity.
Using the same prescription with the original unit
vectors gives $\Gamma_0$. We choose the overall
constant so that $N=N_0$ for the static solution.

First consider the exterior far from the black hole.
Along $z=0$ at large $\rho$, we find
\normalcolor
\begin{equation}
 \frac{N}{N_0}=-\frac{2d}{\ell^2}
 (e+2\ell a_0b_0)^2\rho+O(1).
 \label{eq:rot-far}
\end{equation}
Since $N_0>0$, any nonzero coefficient of $\rho$
makes $N$ negative sufficiently far from the black
hole. Thus the required signature at infinity fixes
\normalcolor
\begin{equation}
 e=-2\ell a_0b_0 .
 \label{eq:rot-tune}
\end{equation}

Now approach the upper endpoint of the horizon rod
from the exterior along $z=\ell$, $\rho=\varepsilon>0$.
Here $w=-\bar\mu_3=\varepsilon$ and
\normalcolor
\begin{equation}
 u=\frac{\varepsilon^2}{2D}+O(\varepsilon^4),\qquad
 v=\frac{\varepsilon^2}{2\ell}+O(\varepsilon^4).
\end{equation}
The static conformal factor and its dressing behave as
\normalcolor
\begin{align}
 N_0&=\frac{d}{2D\varepsilon}+O(1),\notag\\
 \frac{N}{N_0}&=-\frac{dD e^2}{2\ell\varepsilon}+O(1).
\end{align}
Inserting the value of $e$ fixed at infinity yields
\normalcolor
\begin{equation}
 N=-\frac{d^2\ell a_0^2b_0^2}{\varepsilon^2}
 +O(\varepsilon^{-1}).
 \label{eq:rot-obstruction}
\end{equation}
If both rotation parameters are nonzero, the two
orbit-space directions become timelike at exterior
points arbitrarily close to the horizon. A change
of Killing frame leaves $N$ invariant, and either
magnetisation used below rescales the orbit metric by
a positive factor wherever the reduction is spacelike.

For these three-pole dressing data, we must therefore
take $a_0b_0=0$. The two surviving seeds rotate along
$\psi$ when $a_0=0$ and along $\phi$ when $b_0=0$.
A seed carrying two independent spins would require a
different choice of dressing data.
\par\endgroup

To display both seeds in the same coordinates, we use
the transformation of Ref.~\cite{Cisterna:2026rdb},
\begin{align}
 \rho&=\tfrac12 r\sqrt{\Delta_r}\sin(2\theta),\notag\\
 z&=\tfrac12(r^2-\ell)\cos(2\theta)+\tfrac{\ell}{2}.
 \label{eq:BL-map}
\end{align}
We choose the sign and scale of the rotation parameter
$a$ so that it coincides with the spin parameter of the
singly rotating Myers--Perry solution~\cite{MyersPerry1986}
in the flat-background limit. Explicitly,
\begin{equation}
 a=\begin{cases}
 -2\ell b_0,& a_0=0\quad(\psi\text{ rotation}),\\
 -2d a_0,& b_0=0\quad(\phi\text{ rotation}).
 \end{cases}
 \label{eq:BL-spin}
\end{equation}
In either case we set
\begin{align}
 k&=\frac{a^2}{2},\qquad M=\ell+k,\qquad
 \zeta=1-\frac{k}{d},\notag\\
 \Delta_r&=r^2+a^2-2M=r^2-2\ell .
 \label{eq:BL-mass}
\end{align}
Here $M$ is a geometrical mass parameter. Its definition
does not presuppose a prescription for conserved charges
in the magnetic background. For the vacuum seeds $d$
is a length squared. Anticipating the regularity
condition after magnetisation, the same parameters
may be expressed in terms of the field strength $B$ as
\begin{equation}
 d=\frac{3}{2B^2},\qquad
 \ell=M-\frac{a^2}{2},\qquad
 \zeta=1-\frac{a^2B^2}{3}.
 \label{eq:BL-B}
\end{equation}
We take $M>k$ and $\zeta>0$.
The exterior has $r>r_H=\sqrt{2M-a^2}$ and
$0\leq\theta\leq\pi/2$.

For brevity, write $q=r^2/2$, $s=\sin^2\theta$,
$c=\cos^2\theta$ and $h=q-\ell$. Only one Weyl
distance retains a square root. We define
\begin{align}
 R_1&=\sqrt{(d+q-\ell s)^2-4dhs},\notag\\
 T&=\tfrac12(R_1+d+q-\ell s),\notag\\
 U&=T-hs,\qquad V=T+\ell s .
 \label{eq:BL-functions}
\end{align}
Indeed, $(u,v,w)=(\rho^2/(2U),2hs,2qs)$ away
from the axes. It is convenient to define
\begin{align}
 x&=\frac{U}{T},\qquad y=\frac{s}{T},\qquad
 \mathcal C=\frac{dUT}{R_1V^2},\notag\\
 f&=\frac{\Delta_r}{r^2},\qquad
 d\mathcal S^2=\frac{dr^2}{f}+r^2d\theta^2 .
 \label{eq:BL-orbit}
\end{align}
In particular, $N_0(d\rho^2+dz^2)=\mathcal C\,d\mathcal S^2$.
The identities $V=q+dx$ and $Vc=U(1-d\,y)$
simplify the rotating Killing blocks.

\subsection{Rotation along the \texorpdfstring{$\psi$}{psi} direction}
\label{subsec:psi-seed}

For $a_0=0$ the deformation mixes $t_0$ and $\psi_0$,
leaving the norm of $\partial_\phi$ unchanged. The rod
on $-d<z<0$ is generated by
$\partial_{\psi_0}-a\partial_{t_0}$. Before imposing
the angular identifications we therefore set
\begin{equation}
 t_0=\frac{t-a\psi}{\sqrt\zeta},\qquad
 \psi_0=\frac{\psi-at/(2d)}{\sqrt\zeta}.
 \label{eq:BL-boost}
\end{equation}
This makes the rod purely spatial and removes the
leading time--angle mixing at infinity. In this frame
the first vacuum seed reads
\begin{align}
 ds_\psi^2={}&-\frac{U}{d}\,\zeta f
  \frac{P_\psi}{Q_\psi}\,dt^2
  +\mathcal C P_\psi\,d\mathcal S^2\notag\\
 &+\frac{r^2c}{\zeta}\frac{Q_\psi}{P_\psi}
 (d\psi-\omega_\psi dt)^2
 +\frac{d}{U}r^2s\,d\phi^2 ,
 \label{eq:BL-psi}
\end{align}
where
\begin{align}
 P_\psi&=1+\frac{kd}{q}xy,\notag\\
 Q_\psi&=\left(1+\frac{kx}{q}\right)^2
 -\frac{kh}{q^2}\frac{V}{d}(1-d\,y),\notag\\
 \omega_\psi&=\frac{aM}{2q^2Q_\psi}\frac{V}{d}.
 \label{eq:BL-psi-functions}
\end{align}
With $t$ unwrapped, elementary flatness on the finite
$\psi$-axis and on $z>\ell$ requires
\begin{equation}
 \Delta\psi=\frac{2\pi d\sqrt\zeta}{D},\qquad
 \Delta\phi=2\pi .
\end{equation}
At $q=\ell$ one has $V=D$ and $Q_\psi=M^2/\ell^2$.
The horizon generator is therefore
\begin{equation}
 \xi_\psi=\partial_t+\frac{aD}{2dM}\partial_\psi .
 \label{eq:rot-xib}
\end{equation}
Since $\partial_\phi$ remains hypersurface-orthogonal,
we can magnetise this seed by the same Harrison
transformation as in the static case.

\subsection{Rotation along the \texorpdfstring{$\phi$}{phi} direction}
\label{subsec:phi-seed}

For $b_0=0$ the deformation instead mixes $t$ and
$\phi_0$, leaving $G_{\psi\psi}=r^2c$. The choice
$\gamma=2da_0$ removes the time component of the rod
on $z>\ell$. The angular shift
$\phi=\phi_0+a_0t$ sets the connection to zero at
infinity without changing the axial Killing vector.
The second vacuum seed takes the form
\begin{align}
 ds_\phi^2={}&-\frac{U}{d}\,f\frac{P_\phi}{Q_\phi}\,dt^2
 +\mathcal C P_\phi\,d\mathcal S^2\notag\\
 &+r^2c\,d\psi^2
 +\frac{d}{U}r^2s\frac{Q_\phi}{P_\phi}
 (d\phi-\omega_\phi dt)^2 ,
 \label{eq:BL-phi}
\end{align}
where
\begin{align}
 P_\phi&=(1-ky)^2+\frac{kc}{q}(1+\ell y)^2,\notag\\
 Q_\phi&=\left(1+\frac{kx}{q}\right)^2
 -\frac{kh}{q^2}s(1+\ell y)^2,\notag\\
 \omega_\phi&=\frac{aM}{2q^2Q_\phi}\,\zeta x^2 .
 \label{eq:BL-phi-functions}
\end{align}
The regular axes now require
\begin{equation}
 \Delta\psi=\frac{2\pi d\zeta}{D},\qquad
 \Delta\phi=2\pi .
\end{equation}
Since $x=1$ and $Q_\phi=M^2/\ell^2$ on the horizon,
its generator is
\begin{equation}
 \xi_\phi=\partial_t+\frac{a\zeta}{2M}\partial_\phi .
 \label{eq:rot-xia}
\end{equation}
The angular velocities in both branches refer to the
angular coordinates with the periods given above.

The signature can be checked for both seeds at once.
Away from the axes and horizon, $0<x\leq1$ and
$0\leq d\,y\leq1$, so $P_\psi\geq1$ and
$P_\phi\geq\zeta^2$. Moreover,
\begin{align}
 h(1-d\,y)&\leq q,\notag\\
 hs(1+\ell y)^2&=Vy(q-\ell x)\leq qV/d .
\end{align}
Using $V=q+dx$, we obtain for $i=\psi,\phi$
\begin{equation}
 q^2Q_i\geq(q+kx)^2-kqV/d
 =\zeta q^2+kqx+k^2x^2>0 .
\end{equation}
Both seeds retain the original singular half-line
$z<-d$, corresponding to $\theta=\pi/2$ and
$r>\sqrt{2D}$. Its resolution by magnetisation is
addressed below.

For $a=0$ both metrics reduce to Eq.~\eqref{eq:rot-static}.
As $d\to\infty$ at fixed $M,a$, we have
$U/d,V/d,x,\mathcal C,\zeta\to1$ and $d\,y\to s$.
Writing $\varphi$ for the rotating angle, $\chi$ for the
other angle and $p=c$ or $s$ for $\psi$ or $\phi$
rotation, respectively, both metrics reduce to
\begin{align}
 ds_{\rm MP}^2={}&-dt^2+\frac{2M}{\Sigma}
 (dt-ap\,d\varphi)^2\notag\\
 &+\Sigma\left(\frac{dr^2}{\Delta_r}+d\theta^2\right)
 +(r^2+a^2)p\,d\varphi^2\notag\\
 &+r^2(1-p)\,d\chi^2,\qquad
 \Sigma=r^2+a^2(1-p).
 \label{eq:BL-MP}
\end{align}
At finite $d$ the distinction between the branches is
essential. In Eq.~\eqref{eq:BL-phi} the magnetic Killing
field $\partial_\phi$ has nonzero twist for $a\ne0$.
Its magnetisation must therefore retain the
Kaluza--Klein connection.

\section{The Einstein--Maxwell solution}
\label{sec:einstein-maxwell}

We first consider the vacuum seed rotating along $\psi$.
Its magnetic Killing vector $\partial_\phi$ remains
hypersurface-orthogonal and has precisely the same norm
as in the static geometry. This observation allows us to
carry out the magnetisation of Ref.~\cite{Cisterna:2026rdb}
with the same magnetic potential at fixed $d$ and $\ell$.

\subsection{The magnetic Harrison transformation}
\label{subsec:em-map}

We adopt the normalisation
\begin{equation}
 I=\frac{1}{16\pi G_5}\int d^5x\,\sqrt{-g}
 \left(R-F_{AB}F^{AB}\right),\qquad F=dA .
 \label{eq:em-action}
\end{equation}
The corresponding field equations are
\begin{align}
 R_{AB}&=2F_{AC}F_B{}^C-\tfrac13g_{AB}F_{CD}F^{CD},
 \notag\\
 d\star F&=0,\qquad dF=0 .
 \label{eq:em-equations}
\end{align}
Writing the seed as $ds_\psi^2=d\bar s^2+X^2d\phi^2$,
the magnetic Harrison transformation~\cite{Ortaggio:2004}
gives
\begin{align}
 ds_B^2&=\Lambda\,d\bar s^2+\frac{X^2}{\Lambda^2}d\phi^2,
 \notag\\
 A&=\frac{BX^2}{2\Lambda}\,d\phi,\qquad
 \Lambda=1+\frac{B^2}{3}X^2 .
 \label{eq:em-harrison}
\end{align}
The transverse metric $d\bar s^2$ may be stationary.
In particular, the transformation rescales $g_{t\psi}$
and $g_{\psi\psi}$ by the same factor and hence preserves
the angular velocity $-g_{t\psi}/g_{\psi\psi}$.

For the first seed of Sec.~\ref{sec:rotating-seeds} we have
\begin{equation}
 X^2=\frac{r^2 d\sin^2\theta}{U},\qquad
 \Lambda=1+\alpha\frac{q\sin^2\theta}{U},\qquad
 \alpha=\frac{2dB^2}{3}.
 \label{eq:em-X}
\end{equation}
Here and below $d$ denotes the length-squared parameter
of the seed. We initially keep $B$ arbitrary to determine
whether rotation changes the field required for regularity.

\subsection{The metric and regularity of the axes}
\label{subsec:em-solution}

The two components of the $\phi$-axis have different
origins. On $z>\ell$ the vacuum circle already closes
smoothly and $\Lambda\to1$. On $z<-d$ its squared norm
diverges as $\rho^{-2}$, so that for $B\ne0$ the
transformed norm $X^2/\Lambda^2$ vanishes as $\rho^2$.
The rotational correction $P_\psi$ to the orbit metric
tends to unity on both intervals, since $s=0$ on the
first and $U=0$ on the second. The periods required by
elementary flatness are consequently
\begin{align}
 \Delta\phi&=2\pi\lim_{\rho\to0}
 \sqrt{\frac{\rho^2g_{\rho\rho}}{g_{\phi\phi}}}
 \notag\\
 &=\begin{cases}
 2\pi, & z>\ell,\\
 2\pi\alpha^{3/2},& z<-d .
 \end{cases}
 \label{eq:em-cones}
\end{align}
A single identification thus fixes
\begin{equation}
 B^2=\frac{3}{2d},\qquad \Lambda=\frac{V}{U}.
 \label{eq:em-balance}
\end{equation}
Remarkably, the field strength that resolves the naked
singularity of the seed is independent of both the
horizon rod length and the rotation parameter.

Choosing $B>0$, we obtain the rotating black hole
\begin{align}
 ds^2={}&-\frac{V}{d}\,\zeta\,\frac{\Delta_r}{r^2}
 \frac{P_\psi}{Q_\psi}\,dt^2\notag\\
 &+\frac{d\,T P_\psi}{R_1V}
 \left(\frac{r^2}{\Delta_r}dr^2+r^2d\theta^2\right)
 \notag\\
 &+\frac{r^2 J}{\zeta}\frac{Q_\psi}{P_\psi}
 \left(d\psi-\omega_\psi dt\right)^2\notag\\
 &+\frac{d\,U}{V^2}r^2\sin^2\theta\,d\phi^2 ,
 \label{eq:em-metric}\\
 A={}&\sqrt{\frac{3d}{2}}\,
 \frac{r^2\sin^2\theta}{2V}\,d\phi ,
 \label{eq:em-potential}
\end{align}
where $P_\psi$, $Q_\psi$ and $\omega_\psi$ are the
functions in Eq.~\eqref{eq:BL-psi-functions}. We have used
\begin{equation}
 J=1-\frac{d\sin^2\theta}{T}
   =\frac{V\cos^2\theta}{U}.
 \label{eq:em-J}
\end{equation}
The first expression for $J$ removes the apparent
indeterminacy of the second on the newly formed axis.
Direct symbolic substitution of Eqs.~\eqref{eq:em-metric}
and~\eqref{eq:em-potential} into Eq.~\eqref{eq:em-equations}
confirms that all components vanish identically. The change
of variable $y=s/T$ renders the metric functions
rational in $q$ and $y$, allowing the field equations
to be checked by exact polynomial arithmetic.
Moreover, $F=dA_\phi\wedge d\phi$ implies $F\wedge F=0$.
The solution therefore also satisfies the field equations
of five-dimensional ungauged minimal supergravity.

On $-d<z<0$, the Harrison factor cancels from the
elementary flatness condition for the $\psi$-circle.
The angular identifications are thus
\begin{equation}
 \Delta\phi=2\pi,\qquad \Delta\psi=2\pi p_\psi,
 \qquad p_\psi=\frac{d\sqrt\zeta}{D}.
 \label{eq:em-periods}
\end{equation}
The change of axial direction along $\theta=\pi/2$
can be read off directly from the metric. For
$\ell<q<D$ one has $T=d$, $U=D-q$ and $J=0$.
For $q>D$, one instead finds
\begin{equation}
 U=0,\qquad V=q,\qquad J=\frac{q-D}{q-\ell}>0 .
\end{equation}
Thus the $\psi$-circle shrinks on the first interval
and the $\phi$-circle on the second. The potential
in Eq.~\eqref{eq:em-potential} is regular on the northern
axis. On the southern axis we use
\begin{equation}
 A_{\rm S}=A-\sqrt{\frac{3d}{2}}\,d\phi
 =-\sqrt{\frac{3d}{2}}\,\frac{U}{V}\,d\phi .
 \label{eq:em-south}
\end{equation}

It remains to check the common endpoint $z=-d$.
Set $\Psi=\psi/p_\psi$ and introduce
\begin{align}
 \rho&=\epsilon\sin(2\vartheta),\qquad
 z+d=\epsilon\cos(2\vartheta),\notag\\
 \mathcal R^2&=\frac{2d\epsilon}{D},\qquad
 \Psi'=\Psi-\frac{aM}{2d^2\sqrt\zeta}\,t .
\end{align}
To leading order the metric becomes
\begin{align}
 ds^2\simeq{}&-\zeta\,dt^2+d\mathcal R^2
 +\mathcal R^2\big[d\vartheta^2
 +\cos^2\vartheta\,d\phi^2\notag\\
 &\hspace{37mm}+\sin^2\vartheta\,d\Psi'^2\big].
 \label{eq:em-corner}
\end{align}
Both angles have period $2\pi$. Once the polar factors
are extracted, the metric coefficients are analytic in
$\mathcal R^2\cos^2\vartheta$ and
$\mathcal R^2\sin^2\vartheta$. The southern potential
vanishes as $\mathcal R^2\cos^2\vartheta\,d\phi$.
The two axes therefore meet at a regular fixed point.

Finally, the positivity of $P_\psi$ and $Q_\psi$
established in Sec.~\ref{sec:rotating-seeds} gives
\begin{equation}
 g^{tt}=-\frac{d\,r^2 Q_\psi}
 {\zeta V\Delta_r P_\psi}<0,\qquad r>r_H .
\end{equation}
The unwrapped coordinate $t$ is a global time function
in the exterior, which is consequently stably causal.

\subsection{Horizon geometry and asymptotic behaviour}
\label{subsec:em-geometry}

The horizon lies at $r_H=\sqrt{2M-a^2}$. Its generator
is unchanged by magnetisation,
\begin{equation}
 \xi_H=\partial_t+\Omega_H\partial_\psi,\qquad
 \Omega_H=\frac{aD}{2dM}.
 \label{eq:em-omega}
\end{equation}
For the $2\pi$-periodic angle $\Psi$ the angular velocity
is $\Omega_H/p_\psi$. In particular, for $a\ne0$,
$g_{tt}|_H=\Omega_H^2g_{\psi\psi}|_H$ is positive away
from the $\psi$-axis. Since $\partial_t$ is timelike at
large distances, the black hole possesses an ergoregion.

Let $\widetilde\Psi=\Psi-\Omega_H t/p_\psi$ and define
\begin{equation}
 U_H=d+\ell\cos^2\theta,\qquad
 H=U_H+\frac{kd}{\ell}\sin^2\theta .
\end{equation}
Using $P_\psi|_H=H/U_H$ and $Q_\psi|_H=M^2/\ell^2$,
the metric on a spatial horizon section becomes
\begin{align}
 d\gamma_H^2={}&\frac{2d\ell H}{D U_H}\,d\theta^2
 +\frac{2d^2M^2\cos^2\theta}{\ell D H}\,d\widetilde\Psi^2
 \notag\\
 &+\frac{2d\ell U_H\sin^2\theta}{D^2}\,d\phi^2 .
 \label{eq:em-horizon}
\end{align}
The $\phi$- and $\widetilde\Psi$-circles close smoothly
at $\theta=0$ and $\theta=\pi/2$, respectively. The
horizon therefore has topology $S^3$. Its area and
surface gravity are
\begin{align}
 \mathcal A_H&=4\pi^2 M r_H\left(\frac{d}{D}\right)^2,
 \notag\\
 \kappa&=\frac{D\sqrt\zeta}{d}\frac{r_H}{2M}.
 \label{eq:em-area-kappa}
\end{align}
Both coincide with the corresponding quantities of the
rotating vacuum seed for the same angular periods and
normalisation of time. The two transverse factors of
$\Lambda$ cancel the factor $\Lambda^{-2}$ in the
horizon determinant. The lapse squared and the radial metric coefficient
acquire the same factor, which drops out of $\kappa$.

To see that the horizon admits a regular extension,
introduce the ingoing coordinates
\begin{equation}
 v_{\rm in}=t+\frac{1}{2\kappa}
 \ln\left|\frac{r-r_H}{r_H}\right|,\qquad
 \psi_{\rm in}=\psi+\Omega_H(v_{\rm in}-t).
\end{equation}
The simple pole in the radial metric coefficient cancels
by Eq.~\eqref{eq:em-area-kappa}, while
$\omega_\psi-\Omega_H=O(r-r_H)$ ensures that the
angular one-form remains finite.

At large $r$, setting $\Theta=2\theta$, the leading
geometry and magnetic field are
\begin{align}
 ds^2\simeq{}&-\frac{r^2}{2d}\,dt^2
 +\frac{2d}{r^2}\,dr^2+r^2d\psi^2\notag\\
 &+\frac{d}{2}\left(d\Theta^2+\sin^2\Theta\,d\phi^2\right),
 \label{eq:em-asymptotics}\\
 F\simeq{}&\sqrt{\frac{3d}{8}}\sin\Theta\,d\Theta\wedge d\phi .
 \label{eq:em-asymptotic-F}
\end{align}
The mixed component $g_{t\psi}$ is of order unity and
$\omega_\psi=O(r^{-2})$. The geometry is therefore
asymptotically locally $\mathrm{AdS}_3\times S^2$,
with $L_{\mathrm{AdS}_3}=\sqrt{2d}=2R_{S^2}$.
The period of the spatial circle of $\mathrm{AdS}_3$
retains the dependence on the black-hole parameters
through Eq.~\eqref{eq:em-periods}. There is no mixing
between this circle and the azimuth of the magnetic
two-sphere.

\section{The solution in ungauged minimal supergravity}
\label{sec:supergravity}

We now turn to the vacuum seed rotating along $\phi$.
In this case, the axial Killing vector used to introduce
the magnetic field is precisely the one that acquires
a twist. Its reduction gives rise to a nontrivial
Kaluza--Klein vector. As we shall see, the magnetic
transformation couples this vector to its dual and
induces a second rotational component in the metric.

\subsection{Magnetisation along a twisted Killing field}
\label{subsec:sugra-map}

In the normalisation of Sec.~\ref{sec:einstein-maxwell}, the Einstein equations
of five-dimensional ungauged minimal supergravity retain
the form given in Eq.~\eqref{eq:em-equations}, while the
Maxwell equations become
\begin{equation}
 d\star_5 F+\frac{2}{\sqrt3}F\wedge F=0,\qquad dF=0 .
 \label{eq:sg-maxwell}
\end{equation}
We choose the positive orientation
$dt\wedge d\phi\wedge d\psi\wedge dr\wedge d\theta$.

The spacelike reduction of this theory to four dimensions
admits an $\mathrm{SL}(2,\mathbb R)$ duality acting on
the reduced field equations~\cite{MizoguchiTomizawa2011}.
For a vacuum seed we write
\begin{equation}
 ds_\phi^2=X^{-1}ds_4^2+X^2(d\phi+C)^2 .
 \label{eq:sg-reduction}
\end{equation}
In terms of the functions of
Eqs.~\eqref{eq:BL-phi} and~\eqref{eq:BL-phi-functions},
\begin{equation}
 X^2=\frac{r^2d\sin^2\theta}{U}\frac{Q_\phi}{P_\phi},
 \qquad C=-\omega_\phi\,dt .
 \label{eq:sg-seed}
\end{equation}
The vacuum equations guarantee the local existence of
a dual one-form $\widetilde C$ satisfying
\begin{equation}
 d\widetilde C=-X^3\star_4 dC,\qquad
 \widetilde C=\chi\,d\psi ,
 \label{eq:sg-duality}
\end{equation}
where $\star_4$ is defined by $ds_4^2$, with the
orientation fixed by
$\mathrm{vol}_5=X^{-1}\mathrm{vol}_4\wedge(d\phi+C)$
for the seed. In the variables $q=r^2/2$ and
$s=\sin^2\theta$, Eq.~\eqref{eq:sg-duality} reduces to
\begin{align}
 \partial_q\chi&=\frac{(1-s)X^4}{q-\ell}\,
                   \partial_s\omega_\phi,\notag\\
 \partial_s\chi&=-\frac{qX^4}{s}\,\partial_q\omega_\phi .
 \label{eq:sg-chi-diff}
\end{align}
Both equations admit the simple primitive
\begin{equation}
 \chi=-\frac{2aM}{\zeta}
 \left[1-\frac{(d-k)^2y^2}{P_\phi}\right],
 \qquad y=\frac{\sin^2\theta}{T}.
 \label{eq:sg-chi}
\end{equation}
We have fixed the integration constant by requiring
$\chi=0$ on the finite $\psi$-axis. This choice ensures
that the degenerating circle is generated by
$\partial_\psi$ after magnetisation.

Let $\beta=B/\sqrt3$ and $\Lambda=1+\beta^2X^2$.
The magnetic transformation acts on the vacuum data as
\begin{align}
 ds^2&=\frac{\Lambda}{X}ds_4^2+
 \frac{X^2}{\Lambda^2}
 (d\phi+C+\beta^3\widetilde C)^2,\notag\\
 A&=\frac{\sqrt3}{2\Lambda}
 \left[\beta X^2(d\phi+C)-\beta^2\widetilde C\right].
 \label{eq:sg-map}
\end{align}
When the magnetic Killing vector is hypersurface-orthogonal
we may set $C=\widetilde C=0$, recovering precisely
Eq.~\eqref{eq:em-harrison}. For the present seed,
$\widetilde C$ contributes both to the angular metric
and to the Maxwell potential.

\subsection{The metric and regularity of the axes}
\label{subsec:sugra-solution}

In Boyer--Lindquist-like coordinates the resulting
line element and gauge potential read
\begin{align}
 ds^2={}&-\Lambda\frac{U}{d}\frac{\Delta_r}{r^2}
       \frac{P_\phi}{Q_\phi}\,dt^2
       +\Lambda r^2\cos^2\theta\,d\psi^2\notag\\
 &+\Lambda\mathcal C P_\phi
 \left(\frac{r^2}{\Delta_r}dr^2+r^2d\theta^2\right)\notag\\
 &+\frac{X^2}{\Lambda^2}
 \left(d\phi-\omega_\phi dt+\beta^3\chi\,d\psi\right)^2 ,
 \label{eq:sg-metric}\\
 A_{\rm N}={}&\frac{\sqrt3}{2\Lambda}
 \left[\beta X^2(d\phi-\omega_\phi dt)-\beta^2\chi\,d\psi\right].
 \label{eq:sg-potential}
\end{align}
Besides $g_{t\phi}$, the metric now possesses
\begin{equation}
 g_{t\psi}=-\frac{\beta^3X^2}{\Lambda^2}\omega_\phi\chi,
 \qquad g_{\phi\psi}=\frac{\beta^3X^2}{\Lambda^2}\chi .
 \label{eq:sg-mixing}
\end{equation}
The electromagnetic field also acquires electric
components. In particular, the coefficient of
$dq\wedge ds\wedge d\phi\wedge d\psi$ in $F\wedge F$ is
\begin{equation}
 \frac{3\beta^3}{2\Lambda^3}
 \frac{\partial(X^2,\chi)}{\partial(q,s)} ,
 \label{eq:sg-wedge}
\end{equation}
which is generically nonzero for $aB\ne0$.
The Chern--Simons term is therefore essential to the
Maxwell equation in this branch. We have verified by
direct symbolic substitution that the metric and field
strength satisfy the Einstein and Maxwell--Chern--Simons
equations for the regular choice of $B$ derived below.

To determine the required field strength, we first
examine the two components of the $\phi$-axis. At
$\theta=0$ one has $Q_\phi=P_\phi^2$ and $\Lambda=1$.
At $\theta=\pi/2$ with $q>D$ one finds instead
\begin{equation}
 U=0,\quad y=\frac{1}{q-\ell},\quad
 P_\phi=Q_\phi^2=\left(1-\frac{k}{q-\ell}\right)^2 .
\end{equation}
On this second interval the factors due to rotation
enter the required period through $Q_\phi/\sqrt{P_\phi}=1$.
Thus the two periods are again $2\pi$ and
$2\pi(2d\beta^2)^{3/2}$, respectively. Taking the same
magnetic orientation as in Sec.~\ref{sec:einstein-maxwell}, regularity fixes
\begin{equation}
 \beta=\frac{1}{\sqrt{2d}},\qquad B^2=\frac{3}{2d}.
 \label{eq:sg-balance}
\end{equation}
On the remaining interval $\ell<q<D$ at $\theta=\pi/2$,
we have $y=1/d$ and $P_\phi=\zeta^2$. Hence
Eq.~\eqref{eq:sg-chi} gives $\chi=0$, as required.
The complete angular identifications are
\begin{equation}
 \Delta\phi=2\pi,\qquad \Delta\psi=2\pi p_\phi,
 \qquad p_\phi=\frac{d\zeta}{D}.
 \label{eq:sg-periods}
\end{equation}

The potential in Eq.~\eqref{eq:sg-potential} is regular
at the northern pole. At the southern pole we use
\begin{align}
 A_{\rm S}&=A_{\rm N}-\frac{\sqrt3}{2\beta}\,d\phi
 \notag\\
 &=-\frac{\sqrt3}{2\beta\Lambda}
 \left[d\phi+\beta^3\chi\,d\psi+
       (\Lambda-1)\omega_\phi\,dt\right].
 \label{eq:sg-south}
\end{align}
Both potentials yield the same field strength on the
overlap. The distinction between these gauges will be
relevant when discussing the conserved charges.

To examine the turning point at $z=-d$, set
$\Psi=\psi/p_\phi$ and introduce
\begin{align}
 \rho&=\epsilon\sin(2\vartheta),\qquad
 z+d=\epsilon\cos(2\vartheta),\notag\\
 \mathcal R^2&=\frac{2d\zeta}{D}\epsilon .
\end{align}
Here $U=\epsilon\cos^2\vartheta$, $P_\phi\to\zeta^2$
and $Q_\phi\to\zeta$. Since $\Lambda\sim D/(\zeta U)$,
the leading metric is
\begin{align}
 ds^2\simeq{}&-dt^2+d\mathcal R^2+
 \mathcal R^2\big[d\vartheta^2+\cos^2\vartheta\,d\phi^2
 \notag\\
 &\hspace{35mm}+\sin^2\vartheta\,d\Psi^2\big].
 \label{eq:sg-corner}
\end{align}
The identities $\omega_\phi=O(U^2)$ and
$\chi=O(\mathcal R^2\sin^2\vartheta)$ ensure that
the mixed terms have the requisite polar factors.
In particular, the leading term of $A_{\rm S}$ is
$-\sqrt{3/(8d)}\,\mathcal R^2\cos^2\vartheta\,d\phi$.
Both polar angles have period $2\pi$ and the common
fixed point is smooth.

Finally, the angular metric at fixed $t$ is a sum
of two positive squares off the axes. Moreover,
\begin{equation}
 g^{tt}=-\frac{d\,r^2Q_\phi}
 {\Lambda U\Delta_r P_\phi}<0,\qquad r>r_H ,
\end{equation}
where the value on the southern axis is understood
by continuity. The exterior is therefore stably causal.

\subsection{Horizon geometry and asymptotic behaviour}
\label{subsec:sugra-geometry}

Although both $g_{t\phi}$ and $g_{t\psi}$ are nonzero,
the angular part of Eq.~\eqref{eq:sg-metric} immediately
determines the horizon generator. At $r_H=\sqrt{2M-a^2}$
the lapse vanishes and the two angular squares must
vanish separately on the null generator. Thus
\begin{equation}
 \xi_H=\partial_t+\Omega_H^\phi\partial_\phi,\qquad
 \Omega_H^\phi=\frac{a\zeta}{2M},\qquad \Omega_H^\psi=0 .
 \label{eq:sg-omega}
\end{equation}
In the northern gauge $A_{\rm N}(\xi_H)|_H=0$.
The vanishing of $\Omega_H^\psi$ does not require
the corresponding horizon angular momentum to vanish.
We return to this distinction in Sec.~\ref{sec:comparison}.

Let $\widetilde\phi=\phi-\Omega_H^\phi t$,
$U_H=d+\ell\cos^2\theta$ and denote horizon values
by a subscript $H$. In particular,
\begin{align}
 P_H&=\frac{(U_H-k\sin^2\theta)^2+
               (k/\ell)D^2\cos^2\theta}{U_H^2},
 \notag\\
 X_H^2&=\frac{2dM^2\sin^2\theta}{\ell U_H P_H},
 \qquad \Lambda_H=1+\beta^2X_H^2 .
\end{align}
A spatial section of the horizon has induced metric
\begin{align}
 d\gamma_H^2={}&\frac{2d\ell U_H P_H\Lambda_H}{D^2}
 d\theta^2+2\ell\Lambda_H\cos^2\theta\,d\psi^2
 \notag\\
 &+\frac{X_H^2}{\Lambda_H^2}
 \left(d\widetilde\phi+\beta^3\chi_H\,d\psi\right)^2 .
 \label{eq:sg-horizon}
\end{align}
The $\widetilde\phi$-circle closes at $\theta=0$,
whereas $\chi_H=0$ at $\theta=\pi/2$ allows the
$\Psi$-circle to close there. These two primitive
cycles generate the angular lattice, yielding a smooth
horizon of topology $S^3$. Using the periods in
Eq.~\eqref{eq:sg-periods}, we obtain
\begin{align}
 \mathcal A_H&=4\pi^2\zeta M r_H
 \left(\frac{d}{D}\right)^2,\notag\\
 \kappa&=\frac{D}{d}\frac{r_H}{2M}.
 \label{eq:sg-area-kappa}
\end{align}
As in Sec.~\ref{sec:einstein-maxwell}, magnetisation preserves both quantities
relative to the corresponding vacuum seed. The ingoing
coordinates of Sec.~\ref{sec:einstein-maxwell}, with $\psi$
replaced by $\phi$ and $\Omega_H$ by $\Omega_H^\phi$,
remove the radial pole. The additional one-form
$\beta^3\chi\,d\psi$ is finite at the horizon.

A further distinction between the families emerges
at infinity. For fixed $0<\theta<\pi/2$ and $r\to\infty$,
\begin{equation}
 X^2\longrightarrow 2d\tan^2\theta,\qquad
 \chi\longrightarrow\chi_\infty=-\frac{2aM}{\zeta}.
\end{equation}
Setting $\Theta=2\theta$ and $\nu=\beta^3\chi_\infty$,
the leading metric and field strength are
\begin{align}
 ds^2\simeq{}&-\frac{r^2}{2d}dt^2+
 \frac{2d}{r^2}dr^2+r^2d\psi^2\notag\\
 &+\frac d2\left[d\Theta^2+
 \sin^2\Theta(d\phi+\nu\,d\psi)^2\right],
 \label{eq:sg-infinity}\\
 F\simeq{}&\sqrt{\frac{3d}{8}}\sin\Theta\,
 d\Theta\wedge(d\phi+\nu\,d\psi).
 \label{eq:sg-asymptotic-F}
\end{align}
Locally, $\varphi=\phi+\nu\psi$ brings these expressions
to the magnetic $\mathrm{AdS}_3\times S^2$ form.
Globally, a circuit of the $2\pi$-periodic angle $\Psi$
at fixed $\phi$ shifts the azimuth $\varphi$ by
\begin{equation}
 \Delta\varphi=2\pi\alpha_{\rm hol},\qquad
 \alpha_{\rm hol}=p_\phi\nu=-\frac{aM}{D\sqrt{2d}} ,
 \label{eq:sg-holonomy}
\end{equation}
where $\alpha_{\rm hol}$ denotes the dimensionless
angular holonomy of the magnetic two-sphere around
the spatial circle of $\mathrm{AdS}_3$.
Since $k<d$ and $M<D$, one has
$0<|\alpha_{\rm hol}|<1$ for nonzero rotation.
The local change of azimuth therefore fails to preserve
the angular identifications. A circuit of the asymptotic
spatial circle of $\mathrm{AdS}_3$ induces a rotation
of the magnetic two-sphere.

\section{Comparison of the two families}
\label{sec:comparison}

Both families possess a single independent rotation
parameter. In each case only one angular velocity is
nonzero, yet the two solutions differ in the number of
nonvanishing angular momenta. To establish this distinction
we evaluate the charges on a spatial section $\mathcal H$
of the horizon. This also avoids having to prescribe a
reference geometry at infinity in the presence of the
angular identification found in Sec.~\ref{sec:supergravity}.

\subsection{Angular velocities and angular momenta}
\label{subsec:rotation}

We first normalise both axial Killing fields to have
orbits of period $2\pi$. Writing $\Psi=\psi/p_i$, we have
\begin{equation}
 m_\phi=\partial_\phi,\qquad
 m_\Psi=\partial_\Psi=p_i\partial_\psi ,
 \label{eq:comp-generators}
\end{equation}
where $p_i=p_\psi$ in Sec.~\ref{sec:einstein-maxwell}
and $p_i=p_\phi$ in Sec.~\ref{sec:supergravity}.
In this basis, Eqs.~\eqref{eq:em-omega}
and~\eqref{eq:sg-omega} give
\begin{align}
 (\Omega_H^\phi,\Omega_H^\Psi)_{\rm EM}
 &=\left(0,\frac{aD^2}{2Md^2\sqrt\zeta}\right),\notag\\
 (\Omega_H^\phi,\Omega_H^\Psi)_{\rm SG}
 &=\left(\frac{a\zeta}{2M},0\right).
 \label{eq:comp-omega}
\end{align}
Here and below, EM and SG denote the Einstein--Maxwell
and supergravity families, respectively.

Since both solutions satisfy the equations of minimal
supergravity, we may use the same horizon Noether
integral~\cite{AlaeeKhuriKunduri2019} for either family.
In our normalisation, let
\begin{align}
 \mathcal J[m]&=\star d m^\flat
 +4A(m)\left(\star F+\frac{4}{3\sqrt3}A\wedge F\right),
 \notag\\
 J[m]&=\frac{1}{16\pi G_5}\int_{\mathcal H}\mathcal J[m].
 \label{eq:comp-noether}
\end{align}
Here $m^\flat$ is the metric dual of $m$. We use the
invariant potential $A_{\rm N}$, which is smooth over
the entire horizon. Indeed, at $\theta=\pi/2$ on
$\mathcal H$ it is the $\psi$-circle that shrinks and
$A_{\rm N}(\partial_\psi)$ vanishes there in both families.
The southern gauge is needed only beyond the turning
point of the axis.

Set $s=\sin^2\theta$ and orient $\mathcal H$ by
$\eta=ds\wedge d\phi\wedge d\psi$. In the following,
all three-forms are pulled back to $\mathcal H$ and a
prime denotes differentiation with respect to $s$.
For the solution of Sec.~\ref{sec:einstein-maxwell},
both $\star F$ and $A\wedge F$ vanish upon pullback.
The only nonzero contribution is the Komar term
\begin{equation}
 \mathcal J[\partial_\psi]=
 -\frac{2aMD}{\zeta}
 \left[\frac{(1-s)^2}{H}\right]'\eta ,
 \label{eq:comp-em-density}
\end{equation}
where $H=d+\ell(1-s)+(kd/\ell)s$.
Since $H(0)=D$, integration gives
\begin{equation}
 J_\phi^{\rm EM}=0,\qquad
 J_\Psi^{\rm EM}=\frac{\pi Ma}{2G_5}
 \left(\frac{d}{D}\right)^2 .
 \label{eq:comp-em-J}
\end{equation}
One power of $p_\psi$ enters through the generator in
Eq.~\eqref{eq:comp-generators} and the other through
the range of integration.

For the solution of Sec.~\ref{sec:supergravity}, define
$W=\Lambda_H^{-1}$ and write $\chi_H$ for the dual
potential evaluated at the horizon. The first-order
relations~\eqref{eq:sg-chi-diff} give
\begin{align}
 \star d m_\phi^\flat &= W^3\chi_H'\,\eta,\notag\\
 \star d m_\Psi^\flat &=p_\phi\beta^3\chi_H
 W^3\chi_H'\,\eta,\notag\\
 \star F &=\frac{\sqrt3}{2}\beta W^2\chi_H'\,\eta .
 \label{eq:comp-pullbacks}
\end{align}
The pullback of the northern potential is
\begin{equation}
 A_{\rm N}|_{\mathcal H}=\frac{\sqrt3}{2\beta}
 \left[(1-W)d\phi-\beta^3W\chi_H\,d\psi\right].
 \label{eq:comp-AH}
\end{equation}
Combining the gravitational, Maxwell and Chern--Simons
terms in Eq.~\eqref{eq:comp-noether} yields two total
derivatives,
\begin{align}
 \mathcal J[m_\phi]&=\left[(2W-W^2)\chi_H\right]'\eta ,
 \notag\\
 \mathcal J[m_\Psi]&=-p_\phi\beta^3
 \left[(W\chi_H)^2\right]'\eta .
 \label{eq:comp-sg-density}
\end{align}
Using $W(0)=1$, $\chi_H(0)=-2aM/\zeta$ and
$\chi_H(1)=0$, we obtain
\begin{align}
 J_\phi^{\rm SG}&=\frac{\pi Ma}{2G_5}\frac{d}{D},
 \notag\\
 J_\Psi^{\rm SG}&=\frac{\pi\beta^3M^2a^2}{G_5}
 \left(\frac{d}{D}\right)^2 .
 \label{eq:comp-sg-J}
\end{align}
Thus magnetisation along the twisted Killing field
induces a second angular momentum satisfying
\begin{equation}
 J_\Psi^{\rm SG}=\frac{4G_5\beta^3}{\pi}
 \big(J_\phi^{\rm SG}\big)^2,\qquad
 \Omega_H^\Psi=0 .
 \label{eq:comp-induced}
\end{equation}
At fixed magnetic orientation, reversing the seed
rotation reverses $J_\phi^{\rm SG}$ while leaving
$J_\Psi^{\rm SG}$ unchanged. The latter is completely
determined by the first angular momentum and the
external magnetic field.

\subsection{Electromagnetic fields and charges}
\label{subsec:charges}

The two families carry the same magnetic flux through
the asymptotic two-sphere at fixed $t$ and $\psi$.
Orienting this sphere by $d\Theta\wedge d\phi$, we find
\begin{equation}
 \Phi_B=\int_{S^2_\infty}F
 =\oint_{\rm eq}(A_{\rm N}-A_{\rm S})
 =\frac{\pi\sqrt3}{\beta}.
 \label{eq:comp-flux}
\end{equation}
The integral along the equator is taken in the direction
of increasing $\phi$. In particular, the angular shift
in Eq.~\eqref{eq:sg-asymptotic-F} leaves the flux unchanged.

The electric sector distinguishes the two solutions.
By Eq.~\eqref{eq:sg-maxwell}, the three-form
\begin{equation}
 \mathcal P=\star F+\frac{2}{\sqrt3}A\wedge F
 \label{eq:comp-page-form}
\end{equation}
is closed in each gauge patch. We adopt the Page charge
normalisation of Ref.~\cite{AlaeeKhuriKunduri2019},
whose Maxwell potential is $\widehat A=2A$ in our
conventions. Hence
\begin{equation}
 Q_H=\frac{1}{8\pi G_5}\int_{\mathcal H}\mathcal P .
 \label{eq:comp-charge}
\end{equation}
On the horizon, any smooth, single-valued gauge
transformation changes $\mathcal P$ by an exact form
and leaves $Q_H$ invariant.

For the Einstein--Maxwell family $Q_H^{\rm EM}=0$.
For the supergravity family,
Eqs.~\eqref{eq:comp-pullbacks} and~\eqref{eq:comp-AH}
give
\begin{equation}
 \mathcal P|_{\mathcal H}=\frac{\sqrt3}{2}\beta
 (W\chi_H)'\eta .
\end{equation}
The same endpoint data that determine the angular
momenta now yield
\begin{equation}
 Q_H^{\rm SG}=\sqrt3\beta J_\phi^{\rm SG}
 = B J_\phi^{\rm SG}.
 \label{eq:comp-induced-Q}
\end{equation}
The induced electric charge is linear in $B$ at fixed
$J_\phi^{\rm SG}$, whereas the second angular momentum
is cubic in $B$. Neither introduces a new independent
parameter. These relations concern horizon charges.
Transporting the Page integral to infinity would require
accounting for the gauge transition in
Eq.~\eqref{eq:comp-flux}.

\subsection{Static and vanishing-field limits}
\label{subsec:limits}

At fixed $M$ and $d$, setting $a=0$ gives $\ell=M$,
$\zeta=1$, $P_i=Q_i=1$ and $\omega_i=\chi=0$.
Both Harrison factors reduce to $V/U$, and the two
periods of $\psi$ coincide. The common solution is
precisely the static black hole of
Ref.~\cite{Cisterna:2026rdb}. Its line element and
northern potential are
\begin{align}
 ds^2={}&-\frac{V}{d}f\,dt^2+
 \frac{dT}{R_1V}d\mathcal S^2
 +r^2J\,d\psi^2
 +\frac{dU}{V^2}r^2s\,d\phi^2,\notag\\
 A_{\rm N}={}&\sqrt{\frac{3d}{2}}\frac{qs}{V}\,d\phi ,
 \label{eq:comp-static}
\end{align}
where $J$ is given in Eq.~\eqref{eq:em-J}.
Taking $M\to0$ subsequently recovers the homogeneous
magnetic BR universe.

To remove the external field we take $d\to\infty$
at fixed $M$ and $a$. On bounded exterior regions
$X^2$ remains finite, $\Lambda\to1$ and
$A_{\rm N}=O(B)$ in both families. In addition,
$\beta^3\chi\to0$ and the angular shift at infinity
vanishes. Both $p_i$ tend to unity. We thus recover
the singly rotating Myers--Perry geometry~\cite{MyersPerry1986} of
Eq.~\eqref{eq:BL-MP}, with the two rotation planes
interchanged. In either case the surviving angular
momentum and angular velocity are
\begin{equation}
 J_{\rm MP}=\frac{\pi Ma}{2G_5},\qquad
 \Omega_{\rm MP}=\frac{a}{2M}.
\end{equation}
The limit is local. The southern $\phi$-axis begins
at $r=\sqrt{2D}$ and recedes to infinity as $B\to0$.
Consequently, the growth of the flux in
Eq.~\eqref{eq:comp-flux} is consistent with the
vanishing of $F$ at fixed exterior position.

\subsection{Exterior regularity and interior curvature}
\label{subsec:curvature}

The regularity of the exterior can be established
directly from the metric. Away from the axes and the
horizon, the positivity bounds of Sec.~\ref{sec:rotating-seeds}
ensure that both metrics are analytic and nondegenerate.
On the southern axis, where the vacuum seed was
singular, $U$ vanishes. However, the combination $U\Lambda$ reduces to $V$ in the
Einstein--Maxwell family and to $U+qsQ_\phi/P_\phi$
in the supergravity family. Both remain strictly
positive there. The remaining ratio $c/U=J/V$ is
regular by Eq.~\eqref{eq:em-J}.

At the common endpoint of the axes, the apparent
pole in $1/R_1$ also has a simple origin. In local
coordinates $u_1^2=U$ and $u_2^2=R_1-U$, one has
\[
 d\rho^2+dz^2=4R_1(du_1^2+du_2^2).
\]
This cancels the pole in the orbit metric. Since the
distances to the other rod endpoints are nonzero,
the remaining coefficients are analytic in $u_1^2$ and
$u_2^2$ after extracting the polar factors displayed
in Eqs.~\eqref{eq:em-corner} and~\eqref{eq:sg-corner}.
Together with the regular angular periods and the
ingoing charts of Secs.~\ref{sec:einstein-maxwell}
and~\ref{sec:supergravity}, this establishes the
absence of naked curvature singularities in both
exteriors.

It is also important to check whether a causal
geodesic can reach $r=\infty$ at finite affine
parameter, as happens in the four-dimensional
Kerr--BR extension~\cite{Zhou:2026fvj}. Write
$\mathcal N=(-g^{tt})^{-1/2}$ for the lapse. Along a
causal geodesic with affine parameter $\lambda$, let
$E$ and $L_i$ denote the conserved energy and angular
momentum associated with $\partial_t$ and $\partial_i$,
where $i=\psi$ in Sec.~\ref{sec:einstein-maxwell} and
$i=\phi$ in Sec.~\ref{sec:supergravity}. Positivity of
the spatial metric and the causal constraint imply
\[
 \left|\frac{dr}{d\lambda}\right|
 \leq\frac{|E-\omega_i L_i|}{\mathcal N\sqrt{g_{rr}}}.
\]
In both families $\mathcal N\sqrt{g_{rr}}\to1$ and
$\omega_i\to0$ uniformly in $\theta$. The radial
velocity therefore remains bounded, placing the BR
end at infinite affine distance.

The horizon also separates this end from the black-hole
interior. In both families
$g^{qq}=2(q-\ell)/(\Lambda\mathcal C P_i)$.
Immediately inside the future horizon, the gradient
of $q$ is timelike and $q$ decreases along every
future-directed causal curve. Outside, outgoing
null curves at fixed $\theta$ with
$d\phi=\omega_\phi dt$, $d\psi=0$ in the supergravity
family, or $d\psi=\omega_\psi dt$, $d\phi=0$ in the
Einstein--Maxwell family, obey
$dr/dt=\mathcal N/\sqrt{g_{rr}}$ and reach arbitrarily
large $r$. Thus
$q=\ell$ is the event horizon relative to this end.
\par

A simple way to distinguish the interiors is to
evaluate the five-dimensional Kretschmann scalar
$\mathcal K=R_{ABCD}R^{ABCD}$ along the northern
axis. Taking the limit $\theta\to0$ after computing
the curvature, we obtain
\[
 \mathcal K_{\rm EM}=\frac{18M^2}{q^4}
 +\frac{6M}{dq^2}+\frac{19}{d^2}.
\]
Thus the curvature diverges as $q\to0^+$ behind
the horizon at $q=\ell$. In the supergravity family
with $a\ne0$, the same axis admits a local continuation
through $q=0$. Using $q$ as the radial coordinate and
$\varphi=\phi+\nu\psi$ as in Sec.~\ref{sec:supergravity},
the $(q,\psi)$ part of the axis metric behaves as
$-k\,dq^2/(2\ell q)+2q\,d\psi^2$ to leading order.
The shift $\psi\mapsto\psi+\tfrac12\sqrt{k/\ell}\ln|q/\ell|$
removes the pole. Continuing locally to negative $q$,
we find on this axis
\[
 \mathcal K_{\rm SG}\sim
 \frac{96k^2M^2\zeta^2}{(q+k)^6},
 \qquad q\to-k^+ .
\]
On this continuation the original axial Killing
field has norm $g_{\psi\psi}=2q$ at $\theta=0$.
Retaining its periodic identification therefore
gives closed timelike orbits for $-k<q<0$, entirely
behind the horizon.
These local tests exhibit curvature singularities
behind the horizons without determining the topology
of the singular sets or the maximal extensions of
the two spacetimes.

\section{Conclusions}
\label{sec:conclusions}

The key to generating the magnetic Bertotti--Robinson
universe by means of a Harrison transformation lies in
the choice of the vacuum seed. Applied to Minkowski
spacetime, the transformation generates the Melvin
universe. In Ref.~\cite{Cisterna:2026rdb}, we instead
considered a singular Ricci-flat seed admitting a warped
foliation by $\mathrm{AdS}_3$ spacetimes. For a particular
value of the magnetic field strength, the Harrison factor
precisely cancels the warp factor, yielding the direct
product $\mathrm{AdS}_3\times S^2$ supported by a
homogeneous magnetic field. Inserting a finite horizon
rod into the vacuum seed prior to magnetisation then
allowed us to construct a static black hole in this
background. Remarkably, the same value of the field
strength renders both components of the magnetic axis
regular in the presence of the black hole.

Here we have used the inverse-scattering method to
introduce angular momentum into the vacuum black-hole
seed before magnetisation. The two rotation planes
available in five dimensions lead to two inequivalent
constructions. In both we magnetise along $\partial_\phi$.
What distinguishes them is whether rotation imparts
a twist to this Killing field.

For rotation along $\psi$, the Killing field
$\partial_\phi$ remains hypersurface-orthogonal.
The Harrison transformation employed in the static
case thus yields a rotating black hole in
five-dimensional Einstein--Maxwell theory.
For rotation along $\phi$, the twist of the magnetic
Killing field enters the transformation through the
dual of the Kaluza--Klein vector. The resulting
electromagnetic field satisfies $F\wedge F\ne0$
for generic values of the parameters, and the
Chern--Simons interaction of ungauged minimal
supergravity becomes essential. As shown in
Sec.~\ref{sec:comparison}, magnetisation in this
case induces a horizon Page charge and a second horizon
angular momentum. The latter is entirely determined
by the external field and the angular momentum along
$\phi$, even though the horizon angular velocity
along $\psi$ vanishes.

In four dimensions the Kerr--BR extension exposes
a naked ring singularity. In both five-dimensional
families the magnetic two-sphere closes smoothly at
the antipodal pole and the exterior remains regular.
The curvature singularities identified in
Sec.~\ref{subsec:curvature} lie behind the respective
event horizons.

The natural next step is to allow for two independent
angular momenta. As shown in Sec.~\ref{sec:rotating-seeds},
the obstruction arises already in the vacuum seed.
For the three-pole dressing data employed here, activating
both rotation parameters forces the orbit-space metric
to change sign near one endpoint of the horizon rod.
Neither magnetisation can restore Lorentzian signature
there. This leaves open the possibility of a doubly
rotating family. Its construction calls for a more
general treatment of the inverse-scattering problem
that allows both spins to vary independently while
preserving Lorentzian signature throughout the exterior.

Another natural direction is the construction of doubly rotating black
rings in a five-dimensional magnetic Bertotti--Robinson background.
Recently, Hong~\cite{Hong:2026puv} obtained static and singly rotating
black rings in this background by magnetising vacuum seeds along a
hypersurface-orthogonal axial Killing field. Extending this construction
to the case of a twisting axial Killing field, along the lines developed
here in the context of minimal supergravity, could provide a first step
towards the doubly rotating case.

\acknowledgments
A.C. is partially supported by FONDECYT grant No.~1250318. The author used OpenAI's ChatGPT as an auxiliary tool to assist with symbolic computations and the drafting of the manuscript. The author directed the construction and requested independent exact tests of the resulting solutions.

%


\appendix
\section{The two magnetised solutions in Boyer--Lindquist coordinates}
\label{app:explicit-solutions}
\begingroup
\allowdisplaybreaks[1]
We use the coordinates $(t,r,\theta,\psi,\phi)$ of the rotating seeds.
The independent parameters are $M$, $a$ and $B$, with $2M>a^2$, $B>0$ and
$a^2B^2<3$. In both line elements the coefficient of $dr^2$ explicitly
contains $1/(r^2+a^2-2M)$. The remaining factor is positive and finite on
the horizon, so the horizon lies at the singly rotating Myers--Perry radius
\[
   r_H=\sqrt{2M-a^2}.
\]
We take $r>r_H$, $0\leq\theta\leq\pi/2$ and $t\in\mathbb R$.
The two expressions used repeatedly below are
\begin{align*}
 \mathcal R&=\Big\{\big[3/B^2+r^2+(2M-a^2)\sin^2\theta\big]^2\\
 &\quad-4(3/B^2+2M-a^2)r^2\sin^2\theta\Big\}^{1/2},\\
 \sigma&=\frac{2r^2\sin^2\theta}
              {3/B^2+r^2+(2M-a^2)\sin^2\theta+\mathcal R}.
\end{align*}
\subsection{Einstein--Maxwell}
The vacuum seed rotates along $\psi$. Magnetising along the
hypersurface-orthogonal $\partial_\phi$ gives the line element
\begin{align*}
 &ds^2=\frac{1}{(1-a^2B^2/3)[r^2-(2M-a^2)\sigma]}\\
 &\quad\times\Big[(r^2-(2M-a^2)\sigma)^2
              +\tfrac{3a^2}{B^2}\sigma(1-\sigma)\Big]^{-1}\\
 &\quad\times\Bigg\{r^2\Big[r^2-\Big(2M-a^2+\frac{3}{B^2}\Big)\sigma\Big]\\
 &\qquad\times\Big[\big(r^2+a^2-2M\sigma\big)d\psi\\
 &\qquad\quad-a\Big(1+\frac{B^2r^2}{3}
            -\Big(1+\frac{B^2(2M-a^2)}{3}\Big)\sigma\Big)dt\Big]^2\\
 &\qquad-(r^2+a^2-2M)\\
 &\qquad\times\Big[1+\frac{B^2r^2}{3}
             -\Big(1+\frac{B^2(2M-a^2)}{3}\Big)\sigma\Big]\\
 &\qquad\times\Big[\big(r^2-2M\sigma\big)dt\\
 &\qquad\quad
        -a\Big(r^2-\Big(2M-a^2+\frac{3}{B^2}\Big)\sigma\Big)d\psi\Big]^2\Bigg\}\\
 &\quad+\frac{3\big[(r^2-(2M-a^2)\sigma)^2
                +\tfrac{3a^2}{B^2}\sigma(1-\sigma)\big]}
              {B^2\mathcal R[r^2-(2M-a^2)\sigma]}\\
 &\qquad\times\Big(\frac{dr^2}{r^2+a^2-2M}+d\theta^2\Big)
       +\frac{3}{B^2}\sigma(1-\sigma)\,d\phi^2 .
\end{align*}
The northern potential is $A_{\rm N}=3\sigma\,d\phi/(2B)$. The field strength, valid in both gauge patches, is
\begin{align*}
 F={}&\frac{3}{2B\mathcal R}
        \Big[2r(\sin^2\theta-\sigma)\,dr\\
     &\qquad+[r^2-(2M-a^2)\sigma]\sin(2\theta)\,d\theta\Big]
       \wedge d\phi .
\end{align*}
In the original angular coordinates the periods and horizon generator are
\begin{align*}
 \Delta\phi&=2\pi,\qquad
 \Delta\psi=\frac{2\pi\sqrt{1-a^2B^2/3}}{1+B^2(2M-a^2)/3},\\
 \xi_H&=\partial_t+\frac{a}{2M}
       \Big[1+\frac{B^2(2M-a^2)}{3}\Big]\partial_\psi .
\end{align*}

\subsection{Ungauged minimal supergravity}
The vacuum seed rotates along $\phi$, and the magnetic transformation acts
along the same direction. In the original angular frame the line element is
\begin{align*}
 &ds^2=
 \frac{\begin{gathered}
          (r^2-2M\sigma)(r^2+a^2-2M\sigma)\\[-2pt]
          {}-a^2(3/B^2-a^2-2M)\sigma(1-\sigma)
        \end{gathered}}
      {r^2-(2M-a^2)\sigma}
 \\
 &\quad\times\Bigg\{-(r^2+a^2-2M)\\
 &\qquad\times
 \frac{1+B^2r^2/3-(1+B^2(2M-a^2)/3)\sigma}
      {(r^2+a^2-2M\sigma)^2-a^2(r^2+a^2-2M)\sin^2\theta}\,dt^2\\
 &\qquad+\frac{3}{B^2\mathcal R}
       \left(\frac{dr^2}{r^2+a^2-2M}+d\theta^2\right)\\
 &\qquad+\frac{r^2\big[r^2-(2M-a^2+3/B^2)\sigma\big]}
       {(r^2-2M\sigma)^2+a^2r^2\cos^2\theta}\,d\psi^2\Bigg\}\\[2pt]
 &\quad+\frac{3\sigma(1-\sigma)}{B^2}
 \big[(r^2-2M\sigma)^2+a^2r^2\cos^2\theta\big]\\
 &\qquad\times
 \big[(r^2+a^2-2M\sigma)^2-a^2(r^2+a^2-2M)\sin^2\theta\big]\\
 &\qquad\times\Big[(r^2-2M\sigma)(r^2+a^2-2M\sigma)\\
 &\hspace{21mm}{}-a^2(3/B^2-a^2-2M)\sigma(1-\sigma)\Big]^{-2}\\
 &\qquad\times\Bigg[d\phi\\
 &\qquad\quad-\frac{2aM(1-a^2B^2/3)(1-\sigma)^2\,dt}
       {(r^2+a^2-2M\sigma)^2-a^2(r^2+a^2-2M)\sin^2\theta}\\
 &\qquad\quad-\frac{2aMB^3}{3\sqrt{3}(1-a^2B^2/3)}\\
 &\qquad\quad\times
 \left(1-\frac{(3/B^2-a^2)^2\sigma^2}
       {(r^2-2M\sigma)^2+a^2r^2\cos^2\theta}\right)d\psi
 \Bigg]^2 .
\end{align*}
In this frame the angular periods and horizon generator are
\begin{align*}
 \Delta\phi&=2\pi,\qquad
 \Delta\psi=\frac{2\pi(1-a^2B^2/3)}{1+B^2(2M-a^2)/3},\\
 \xi_H&=\partial_t+\frac{a(1-a^2B^2/3)}{2M}\,\partial_\phi .
\end{align*}

\subsubsection*{Supergravity gauge field}
\setlength{\jot}{2pt}
The potential regular on the northern axis is
\begin{align*}
 &A_{\rm N}=
 \frac{3/(2B)}{\begin{gathered}
       (r^2-2M\sigma)(r^2+a^2-2M\sigma)\\[-2pt]
       {}-a^2(3/B^2-a^2-2M)\sigma(1-\sigma)
       \end{gathered}}\\
 &\quad\times\Biggl\{
 \sigma\Bigl[(r^2+a^2-2M\sigma)^2\\*[-1pt]
 &\qquad\qquad{}-a^2(r^2+a^2-2M)\sin^2\theta\Bigr]d\phi\\
 &\qquad{}-2aM(1-a^2B^2/3)\sigma(1-\sigma)^2\,dt\\
 &\qquad{}+\frac{2aMB^3(1-\sigma)}{3\sqrt{3}(1-a^2B^2/3)}\Bigl[(r^2-2M\sigma)^2\\
 &\qquad\qquad{}+a^2r^2\cos^2\theta
        -(3/B^2-a^2)^2\sigma^2\Bigr]d\psi\Biggr\}.
\end{align*}
The field strength in either gauge patch is
\begin{align*}
 &F=\frac{3}{2B\left[\begin{gathered}
          (r^2-2M\sigma)(r^2+a^2-2M\sigma)\\[-2pt]
          {}-a^2(3/B^2-a^2-2M)\sigma(1-\sigma)
         \end{gathered}\right]}\\
 &\times\Biggl\{\Biggl[
 \Bigl[(r^2-2M\sigma)(r^2+a^2-2M\sigma)\\
 &\qquad{}-a^2(3/B^2-a^2+2M)\sigma(1-\sigma)\Bigr]\\
 &\quad\times\frac{\begin{gathered}
        2r(\sin^2\theta-\sigma)\,dr\\[-2pt]
        {}+[r^2-(2M-a^2)\sigma]\sin(2\theta)\,d\theta
        \end{gathered}}{\mathcal R}\\
 &\quad{}+a^2\sigma(1-\sigma)\big[2r\,dr
          +(2M-a^2)\sin(2\theta)\,d\theta\big]\Biggr]\\
 &\quad\wedge\left(d\phi-\frac{2aMB^3}{\sqrt{3}(3-a^2B^2)}\,d\psi\right)\\[2pt]
 &{}+2aM(1-a^2B^2/3)\sigma(1-\sigma)\\
 &\quad\times\frac{\begin{gathered}
        2r(\sin^2\theta-\sigma)\,dr\\[-2pt]
        {}+[r^2-(2M-a^2)\sigma]\sin(2\theta)\,d\theta
        \end{gathered}}{\mathcal R}
 \wedge\left(dt-\frac{\sqrt{3}}B\,d\psi\right)\\[2pt]
 &{}+\frac{1}{\begin{gathered}
          (r^2-2M\sigma)(r^2+a^2-2M\sigma)\\[-2pt]
          {}-a^2(3/B^2-a^2-2M)\sigma(1-\sigma)
         \end{gathered}}\\
 &\quad\times\Biggl[\Bigl[r^2(r^2+a^2)(1-2\sigma)
        +2M(2r^2+a^2-2M)\sigma^2\Bigr]\\
 &\qquad\times\frac{\begin{gathered}
        2r(\sin^2\theta-\sigma)\,dr\\[-2pt]
        {}+[r^2-(2M-a^2)\sigma]\sin(2\theta)\,d\theta
        \end{gathered}}{\mathcal R}\\
 &\qquad{}-2r\sigma(1-\sigma)(2r^2+a^2-4M\sigma)\,dr\Biggr]\\
 &\quad\wedge\Biggl[a^2\big[r^2+a^2
              +(2M-a^2)\sin^2\theta-4M\sigma\big]\\
 &\qquad\times\left(d\phi-\frac{2aMB^3}{\sqrt{3}(3-a^2B^2)}\,d\psi\right)\\
 &\qquad{}-2aM(1-a^2B^2/3)\\
 &\qquad\quad\times
       \left((1-\sigma)\,dt+\frac{\sqrt{3}\sigma}{B}\,d\psi\right)\Biggr]\Biggr\}.
\end{align*}
For either family the southern potential is $A_{\rm S}=A_{\rm N}-3\,d\phi/(2B)$.
The two expressions for the potential give the same $F$ on the overlap.
On $\theta=\pi/2$, the $\psi$-axis and the southern $\phi$-axis meet at
$r^2=2M-a^2+3/B^2$. Axis values are understood in regular polar coordinates.
At fixed $M,a,r,\theta$, the limit $B\to0$ gives $F\to0$ and the singly
rotating Myers--Perry metric, with $\Omega_H=a/(2M)$ along $\psi$ in the
Einstein--Maxwell family and along $\phi$ in the supergravity family.
\endgroup

\bibliography{biblio}

\end{document}